\documentclass[aps,pra,onecolumn,superscriptaddress,nofootinbib]{revtex4-2}

\usepackage{graphicx}
\usepackage{enumerate}
\usepackage{epsfig,subfigure}
\usepackage{amsmath,amssymb,latexsym}
\usepackage{ascmac}
\usepackage{color}
\usepackage{bm}
\usepackage{url}
\usepackage{enumitem}
\usepackage{natbib}
\usepackage{hyperref}
\usepackage{braket}

\def\U#1{{\rm #1}}

\newtheorem{pro}{{\bf Proposition}}

\newcommand{\expect}[1]{\left\langle #1 \right\rangle}

\def\Pr{\U{Pr}}
\def\tr{\U{Tr}}

\begin{document}
\title{
Differential-phase-shift QKD with correlated sources characterized by vacuum-state emission probabilities
}
\author{Akihiro Mizutani}
\thanks{Author to whom any correspondence should be addressed. mizutani@eng.u-toyama.ac.jp}
\affiliation{Faculty of Engineering, University of Toyama, Gofuku 3190, Toyama 930-8555, Japan}

\author{Guillermo Curr\'{a}s-Lorenzo}
\affiliation{Vigo Quantum Communication Center, University of Vigo, Vigo E-36310, Spain}
\affiliation{School of Telecommunication Engineering, Department of Signal Theory and Communications, University of Vigo, Vigo E-36310, Spain}
\affiliation{atlanTTic Research Center, University of Vigo, Vigo E-36310, Spain}

\author{\'{A}lvaro Navarrete}
\affiliation{Faculty of Engineering, University of Toyama, Gofuku 3190, Toyama 930-8555, Japan}
\affiliation{Vigo Quantum Communication Center, University of Vigo, Vigo E-36310, Spain}
\affiliation{School of Telecommunication Engineering, Department of Signal Theory and Communications, University of Vigo, Vigo E-36310, Spain}
\affiliation{atlanTTic Research Center, University of Vigo, Vigo E-36310, Spain}

\author{Margarida Pereira}
\affiliation{Vigo Quantum Communication Center, University of Vigo, Vigo E-36310, Spain}
\affiliation{School of Telecommunication Engineering, Department of Signal Theory and Communications, University of Vigo, Vigo E-36310, Spain}
\affiliation{atlanTTic Research Center, University of Vigo, Vigo E-36310, Spain}

\begin{abstract}
High-clock-rate operation is a major practical advantage of differential-phase-shift quantum key distribution (DPS QKD). 
However, high-speed modulation can introduce correlations between emitted pulses, 
in which case existing DPS security proofs do not directly apply. Here, we prove the security of DPS QKD 
with correlated sources, requiring only an upper bound \(l_c\) on the correlation length and lower bounds on the vacuum-state emission probabilities of Alice's pulses for source characterization.
The key idea is to reduce phase-error estimation to the existing
analysis for uncorrelated sources by modifying Bob's receiver 
to use a single \((l_c+1)\)-pulse-delay Mach--Zehnder interferometer. 
For nearest-neighbor correlations, our numerical results indicate megabit-scale secret-key generation per hour over tens of kilometers. 
Our analysis also applies to uncorrelated sources, for which it yields higher key rates than earlier DPS proofs, while requiring less source characterization. 
These results show that DPS QKD can achieve practical key generation under substantially reduced source-characterization requirements.
\end{abstract}
\maketitle

\section{Introduction}
\label{sec:intro}
Quantum key distribution (QKD) enables distant parties to share information-theoretically secure secret keys~\cite{BB84,LoN2014,Pirandola}.
Among the protocols proposed so far, differential-phase-shift (DPS) QKD~\cite{2022dpprl,2023dppra}
is attractive for practical implementations because it is well suited to high-clock-rate operation~\cite{takesue2009,takesue2007} and uses a simple experimental setup consisting of a laser source and a passive receiver.
Owing to these advantages, the DPS protocol has been extensively studied from both theoretical and experimental perspectives~\cite{honjo2004,waks2006,diamanti2006,takesue2007,takesue2009,wen2009,wang2012,mizutani2018,martin,npj2019,2020dpspra,2023dpsprr}.\footnote{Reference~\cite{spain} analyzes the finite-size security of a related protocol called relativistic phase shift keying.} It has also been implemented in field QKD networks, including the Tokyo QKD network~\cite{2011tokyoqkdNW}.

Another important advantage of DPS QKD is the simplicity of
its source characterization~\cite{npj2019,2020dpspra}.
For independent pulses, Ref.~\cite{2020dpspra} establishes
security without requiring a detailed model of the emitted
states.
Its analysis uses upper and lower bounds on the possibly
bit-dependent vacuum-state emission probabilities of Alice's
pulses, together with upper bounds on the probabilities that
a three-pulse block contains at least \(n=1,2,3\) photons.
In practice, however, high-speed QKD systems can exhibit
non-negligible correlations between the emitted
pulses~\cite{yoshinonpj2018,marcomini2025,trefilov2025,agulleiro2025}, and so
security proofs that assume independent emissions do not
directly apply to such correlated sources.
To address this limitation, security analyses incorporating
source correlations have been developed for several QKD
protocols, including BB84-type
protocols~\cite{pereira2020,pereira2023,currasEncoder2026,tupkaryarqand2026}, 
a two-state sending-or-not-sending (SNS) protocol~\cite{li2026}, 
and the
round-robin differential-phase-shift (RRDPS)
protocol~\cite{prakatomizu}.
Since high-clock-rate operation is a major practical
advantage of DPS QKD, accounting for source correlations
is an essential step towards a realistic security guarantee
for its practical implementations.

In this work, we extend the security proof of DPS QKD to correlated
emissions while substantially reducing the source characterization
required. 
Given an upper bound \(l_c\ge0\) on the correlation length,
only lower bounds on the vacuum-state emission probabilities
are required.
Our protocol requires a single modification to Bob's receiver:
the delay of its Mach--Zehnder interferometer (MZI) is changed
from one to \(l_c+1\) pulse intervals.
This modification simply involves adjusting the interferometer's
optical path-length difference, enabling us to reduce
phase-error estimation for a correlated source (CS) to the
existing analysis for an uncorrelated source (US).

Our security proof is based on the complementarity
approach~\cite{koashi2009}, whose central task is to upper-bound
the phase-error rate associated with
a virtual complementary-basis measurement of the sifted key. 
We use Theorem~2 in the Supplemental Material of Ref.~\cite{liftingup2026}, which we refer to as the reduction theorem.
To apply it to DPS QKD, we partition the emitted pulses into \(l_c+1\)
groups according to their pulse indices modulo \(l_c+1\).
The modified MZI interferes only pulses within the same group,
so each group behaves as an effective DPS pulse train.
We then apply the reduction theorem group by group to obtain
a phase-error bound for the CS protocol from the existing
US DPS security proof~\cite{npj2019}.

The receiver remains passive and uses a single MZI regardless
of the correlation length.
By comparison, the correlated-source RRDPS implementation
of Ref.~\cite{prakatomizu} requires an active optical switch
and \(l_c+1\) variable-delay interferometers.
An equivalent DPS implementation could route each group
to its own MZI, but this is unnecessary:
a single \((l_c+1)\)-pulse-delay MZI processes all groups,
and detection events from different groups occur in distinct
time slots.
Thus, accommodating source correlations does not require
additional interferometers or active routing of the groups.

Based on our security proof, we numerically evaluate the
resulting key generation rate. 
For nearest-neighbor correlations and a bit error rate
of \(1\%\), the results indicate that megabit-scale
secret-key generation per hour is possible over tens
of kilometers. 
Our analysis also applies to uncorrelated sources (\(l_c=0\)),
for which Bob uses the standard one-pulse-delay MZI. 
To our knowledge, Refs.~\cite{npj2019,2020dpspra} are the security proofs of
DPS QKD that require the least source characterization to date.
For \(l_c=0\), our analysis improves on them in two respects.
First, it requires even less characterization, namely only lower bounds on
the possibly bit-dependent vacuum-state emission probabilities.
Second, for the coherent-state model considered in Sec.~\ref{sec:simulation}, our analysis yields higher key rates than both references.
Our result therefore advances the state of the art for DPS QKD with simply
characterized sources even in the absence of source correlations.
These results demonstrate that practically meaningful
key rates can be achieved for both uncorrelated and
correlated sources under substantially reduced source-characterization requirements.

The paper is organized as follows. 
In Sec.~\ref{sec:proofidea}, we explain the proof idea and the protocol design, 
emphasizing the role of the \((l_c+1)\)-pulse-delay interferometer. 
In Sec.~\ref{sec:assumptions}, we describe the assumptions on users' devices based on the correlated source model. 
In Sec.~\ref{sec:protocol}, we present the DPS protocol considered in this work. 
In Sec.~\ref{sec:security}, we prove the security of the protocol 
using the reduction theorem of Ref.~\cite{liftingup2026}. 
In Sec.~\ref{sec:simulation}, we present the result of numerical key-rate simulation. 
Finally, Sec.~\ref{sec:conclusion} concludes the paper.

\section{Proof idea and protocol design}
\label{sec:proofidea}

In this section, we explain the basic idea of our security proof
using the reduction theorem~\cite{liftingup2026}
and why Bob's MZI has an \((l_c+1)\)-pulse delay.
Our goal here is to give an intuitive overview of how the
security proof for CSs is reduced to a previously established
proof for USs, and to identify the two ingredients that this reduction requires. 
The full security proof is given in Sec.~\ref{sec:security}.
Let us first recall the role of the US proof.
Suppose that a phase-error-rate bound has already been derived against an 
arbitrary completely positive trace-preserving 
(CPTP) map representing Eve's attack on all optical pulses
emitted by Alice. In the case of DPS QKD, such a proof is provided in
Ref.~\cite{npj2019}.
Here, we explain how to apply the reduction theorem to DPS QKD 
so that the existing
US phase-error-rate bound can be used in the
correlated-source setting.

The intuition is simple. 
For this overview, we assume that the CS emits pure states. 
Mixed CS states are treated using fixed purifications
in Sec.~\ref{sec:security}. 
Consider the actual CS protocol, in which Eve applies an
arbitrary CPTP map \(\mathcal{W}\) to the transmitted optical
systems \(T_1,\ldots,T_N\), where \(N\) denotes the total
number of emitted pulses. 
Fix one group of pulse indices modulo \(l_c+1\), defined
precisely below, and fix the encoding bits in all other groups.
The conditional CS state family is the collection of states
on all \(N\) transmitted systems obtained by varying the
encoding-bit sequence in the chosen group over all possible
values.
We consider a corresponding virtual US protocol whose
encoding bits are those of the chosen group.
A US state family is the collection of global states of
all transmitted pulses in this virtual protocol, one for
each possible sequence of these bits.
We call this family {\it admissible} if it satisfies
the source assumptions required by the US proof of
Ref.~\cite{npj2019}.

If an isometry \(V\) maps each state in an admissible
US family to the corresponding state in the conditional
CS family, the conditional CS protocol can be viewed as
a virtual US protocol in which \(V\) is applied before
Eve's attack.
The US family and \(V\) may depend on the chosen group
and the fixed bits in the other groups, but \(V\) must
be the same for all encoding-bit sequences in the chosen group.
For a state \(\ket{\psi}\) in this US family,
Eve's effective action in the virtual US protocol is
\begin{align}
    \ket{\psi}\bra{\psi}
    \longmapsto
    \mathcal{W}(V\ket{\psi}\bra{\psi}V^\dagger).
\end{align}
Since \(V\) is an isometry and \(\mathcal{W}\) is a CPTP map,
this effective action is a CPTP map covered by the US proof.
The US phase-error-rate bound therefore also bounds
the phase-error rate of the chosen group in the conditional
CS protocol, provided that Alice and Bob perform the same
measurements and classical processing for that group
as in the US protocol.

We now define the group decomposition explicitly.
For a CS with an upper bound \(l_c\geq0\) on its
correlation length, the emitted pulses are divided into
\(L:=l_c+1\) groups according to their pulse
indices modulo \(L\).
The \(w\)th group is then defined as
\begin{align}
    I_w
    :=
    \{k\in\{1,2,\ldots,N\}: k\equiv w \pmod{L}\},
    \qquad
    w\in\{1,\ldots,L\},
    \label{def:Iw}
\end{align}
and the CS-to-US reduction is then employed group by group. 
When applying the reduction theorem to the DPS protocol, we need to
consider two key points. 
The first point concerns the source states.
For each group \(I_w\) and each fixed choice of the
encoding bits in the other groups, we construct an
admissible US state family whose Gram matrix coincides
with that of the corresponding conditional CS state family.
Since two pure-state families with the same Gram matrix
are related by an isometry,
this construction gives the required isometry \(V\). 
The US proof of Ref.~\cite{npj2019} requires several
source assumptions, including the photon-number 
upper bounds \(q_n\) on the probabilities that three
consecutive emitted pulses contain at least \(n=1,2,3\)
photons, and the condition that the vacuum-state emission
probability of each pulse is independent of the bit value. 
These assumptions are imposed on the constructed US family
and need not hold for the actual CS. 
In our construction, the required photon-number tail
bounds \(q_n\) for this admissible US are derived from 
lower bounds on the vacuum-state emission
probabilities of the CS.

The second point concerns Bob's measurement.
In the standard DPS protocol, information is encoded in
the relative phase between adjacent pulses, and Bob reads
out this relative phase using a one-pulse-delay MZI.
For a CS protocol with \(l_c\geq1\), adjacent pulses belong
to different groups, so the standard one-pulse-delay MZI
would couple different groups.
We therefore use an \(L\)-pulse-delay MZI to keep each
interference measurement within a single group.
For \(l_c=0\),  Bob uses the standard one-pulse-delay MZI. 
With this choice, pulse \(k\) interferes with pulse \(k+L\), so only pulses belonging to the same group
interfere with one another.
Each group then behaves as an effective DPS pulse train. 
Using the same three-pulse block structure, detection rules,
and key-bit assignments as in the US protocol allows us
to identify the group-wise detection counts and bit error
rates observed in the actual CS protocol with the
corresponding observables used in the US proof.

Combining these two points, we can use the US proof of Ref.~\cite{npj2019} to bound the phase-error rate of the CS protocol.
The first ingredient uses the source assumptions imposed
on the CSs to establish an isometric relation between
each conditional CS state family and an admissible US state family.
The second ingredient ensures that Bob's measurement data
have the same group-wise structure as the data used in
the US phase-error estimation.
These points are discussed in detail in Sec.~\ref{sec:security}.

\section{Assumptions on devices for DPS QKD with source correlation}
\label{sec:assumptions}

Let \(N\) be the total number of emitted pulses and
\(\bm j:=(j_1,\ldots,j_N)\in\{0,1\}^N\) be Alice's encoding-bit string.
Her source satisfies the following assumptions.
\begin{enumerate}[label=(A\arabic*)]
\item
\label{ass:A1}
Conditioned on \(\bm j\), the joint state of the transmitted
systems \(\bm T:=T_1\cdots T_N\) is
\begin{align}
    \hat{\rho}_{\bm T}^{\bm j}
    :=
    \bigotimes_{k=1}^{N}
    \hat{\rho}_{T_k}^{j_k\mid j_{k-1},\ldots,j_{k-l_c}}.
    \label{eq:staterho}
\end{align}
Here, \(T_k\) denotes the \(k\)th transmitted pulse, and
\(l_c\geq0\) is a known integer upper bound on the correlation
length.
Each factor depends only on \(j_k\) and the preceding
\(l_c\) encoding bits.
Any system purifying the emitted states is retained inside
Alice's laboratory and is inaccessible to Eve.

\item
For every \(k\) and every choice of \(j_k,\ldots,j_{k-l_c}\),
the vacuum-state emission probability satisfies
\begin{align}
    \tr\left[
        \ket{\U{vac}}_{T_k}\bra{\U{vac}}
        \hat{\rho}_{T_k}^{j_k\mid j_{k-1},\ldots,j_{k-l_c}}
    \right]
    \geq p_{\mathrm{vac}}^{\U{L}},
    \label{eq:vac}
\end{align}
where \(0<p_{\mathrm{vac}}^{\U{L}}<1\) is a known constant.
\end{enumerate}

Let \(B_k\) denote the \(k\)th system measured by Bob after
Eve's attack.
His receiver satisfies the following assumptions.

\begin{enumerate}[label=(B\arabic*)]
\item
Bob uses an MZI with two 50:50 beam splitters and a delay
of \(L=l_c+1\) pulse intervals.
It interferes \(B_k\) with \(B_{k+L}\), so that interference
occurs only within each group \(I_w\) defined in
Eq.~\eqref{def:Iw}.

\item
The two output ports are monitored by photon-number-resolving
detectors labeled \(0\) and \(1\), each distinguishing zero,
one, and multiple photons in a given optical mode.
Both detectors have identical quantum efficiencies and
dark count probabilities.
\item
\label{ass:B3}
Each group \(I_w\) is partitioned into consecutive,
disjoint three-pulse blocks \((k,k+L,k+2L)\),
with \(k\in K_w\), where
\begin{align}
    K_w:=\{k:k\equiv w\pmod{3L}\}.
\end{align}
\end{enumerate}

\section{Actual protocol}
\label{sec:protocol}

\begin{figure*}[t]
    \centering
    \includegraphics[width=14.5cm]{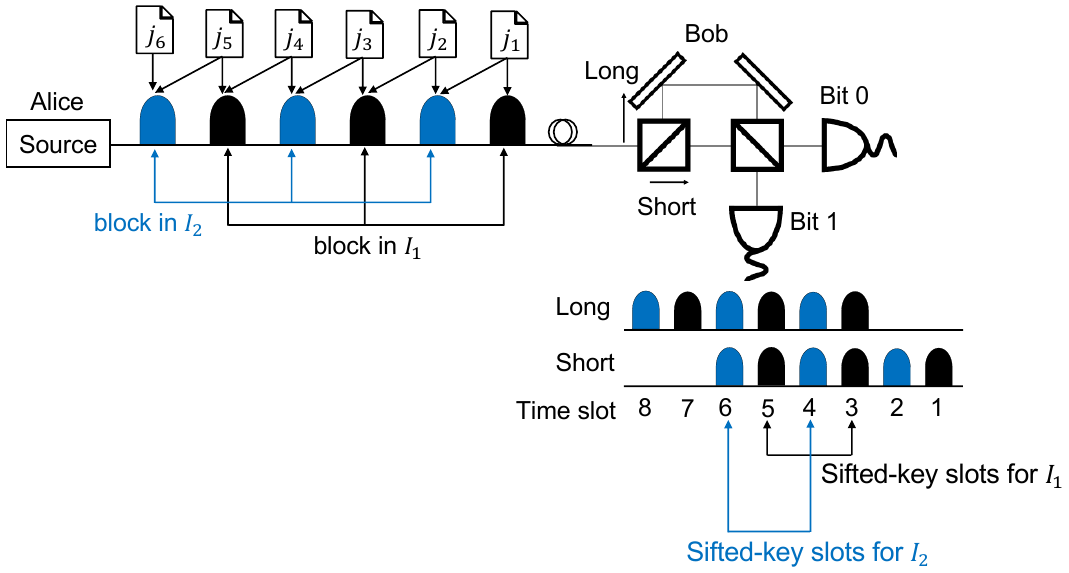}
    \caption{
    Schematic of the protocol for \(l_c=1\), \(L=2\),
    and \(M=1\) (\(N=6\)).
    The arrows indicate that \(j_k\) affects the states
    of pulses \(k\) and \(k+1\).
    The black and blue pulses form one block each in
    \(I_1=\{1,3,5\}\) and \(I_2=\{2,4,6\}\), respectively.
    Bob's two-pulse-delay MZI interferes successive pulses
    within each group.
    The lower diagram shows the temporal overlap of
    components from the long and short arms.
    A detected event requires exactly one photon detected
    in total across both detectors in slots \(3\) and \(5\)
    for \(I_1\), or in slots \(4\) and \(6\) for \(I_2\).
    }
    \label{fig:actualprotocol}
\end{figure*}

We take \(N=3ML\) for a positive integer \(M\), giving
\(M\) three-pulse blocks per group. 
Figure~\ref{fig:actualprotocol} illustrates the case
\(l_c=1\) and \(M=1\).
All public communication is authenticated.
The protocol proceeds as follows.

\begin{enumerate}[label=(P\arabic*)]
\item
Alice chooses \(\bm j\in\{0,1\}^N\) uniformly at random
and sends Bob the state \(\hat{\rho}_{\bm T}^{\bm j}\)
defined in Eq.~\eqref{eq:staterho}.

\item
Bob measures the incoming pulse train using the
\(L\)-pulse-delay MZI.
For each block defined in \ref{ass:B3}, a detected event occurs
if exactly one photon is detected in total across both
detectors in the two internal interference slots
corresponding to \((k,k+L)\) and \((k+L,k+2L)\),
labeled \(\tau=1,2\), respectively.
Outcomes from interference across block boundaries are
ignored, since only interference within a block is used
for raw-key generation.
For each detected event, Bob announces the block index
\(k\) and the time-slot index \(\tau\) of the detection,
and sets his raw key bit \(b_B\) to the label of the
detector that clicked.

\item
Upon receiving \((k,\tau)\), Alice assigns her raw key bit as
\[
    b_A=j_{k+(\tau-1)L}\oplus j_{k+\tau L}.
\]

\item
Alice and Bob retain the raw key bits corresponding
to the detected events.

\item
Alice selects each raw-key position with probability
\(p_{\mathrm{samp}}(N)\), independently of the other positions
and the bit values, and announces the selected positions.
Alice and Bob reveal the corresponding sample bits and
calculate the observed bit error rate
\(e_{\mathrm{bit}}^{(w),\U{obs}}\) for each group.
They discard the sample bits and concatenate the remaining
bits from all groups to form their sifted keys.
We choose \(p_{\mathrm{samp}}(N)\to0\) as \(N\to\infty\),
while ensuring that the sample size in every group
tends to infinity.

\item
Let \(N_{\U{sift}}^{(w)}\) be the number of sifted-key bits
from group \(I_w\).
The observed sifted-key rate per emitted block in this group is
\begin{align}
    Q^{(w),\U{obs}}
    :=
    \frac{N_{\U{sift}}^{(w)}}{M}.
    \label{def:qwobs}
\end{align}
These counts are determined from Bob's detection
announcements and Alice's announced sample positions.

\item
Alice and Bob perform error correction followed by privacy
amplification, whose compression is determined by an
upper bound on the phase-error rate.
\end{enumerate}

\section{Security proof of correlated-source DPS}
\label{sec:security}
In this section, we prove the security of the DPS protocol with the CS described above.
Our proof is based on the complementarity approach~\cite{koashi2009}, whose central task is to upper-bound the phase-error rate.
To this end, we use the reduction theorem established in Ref.~\cite{liftingup2026}, which reduces the phase-error-rate estimation for a CS to that for a US.
In particular, Theorem 2 of Ref.~\cite{liftingup2026} 
allows a phase-error-rate bound established for uncorrelated pure sources to be applied to CSs under suitable conditions.

Besides the availability of a US phase-error bound, Theorem~2 of
Ref.~\cite{liftingup2026} has a single explicit hypothesis: each conditional
CS state family must be related by an isometry to an admissible US state
family.
This is Requirement~1 below.
The theorem is, however, formulated for a generic prepare-and-measure
protocol in which Alice's sifted-key bit in each round is her setting in
that round.
DPS QKD does not have this form, since its detected events are defined on
three-pulse blocks and each sifted-key bit is the parity of two encoding
bits.
This is not an obstacle, because the proof of Theorem~2 relies only on two
structural properties of the protocol, not on its specific form.
First, Alice's encoding bits are chosen independently.
Second, for each group \(I_w\) in Eq.~\eqref{def:Iw}, all operations that
determine its announced data, its sifted-key bits, and its phase errors act
only on the systems of that group and coincide with those of the US protocol.
In the setting of Ref.~\cite{liftingup2026}, these properties hold by
construction, which is why they do not appear among the hypotheses of the
theorem; Ref.~\cite{liftingup2026} also remarks that its results extend to
more general key-extraction rules.
Here, we state them explicitly as Requirement~2.
This makes the theorem directly applicable to DPS QKD and, more generally,
to protocols whose sifted-key bits are not single-round settings.

In Sec.~\ref{sec:ourth2}, we state the two requirements and formulate the reduction for DPS QKD as Proposition~\ref{pro:lifting}. 
Since the phase-error rate estimation for the DPS protocol
with USs has already been established in Ref.~\cite{npj2019}, our remaining
task is to verify the two requirements for the DPS protocol
with the CS considered in this paper, which we do in
Secs.~\ref{sec:reuirement1} and~\ref{sec:reuirement2}.
The resulting phase-error bound is given in Sec.~\ref{sec:ephbound}.

\subsection{Formulation of Theorem~2 of Ref.~\cite{liftingup2026} for the present setting}
\label{sec:ourth2}
Let \(\mathcal{S}_M(q_1,q_2,q_3)\) denote 
the set of admissible families of global pure product states for the \(M\)-block US DPS protocol of Ref.~\cite{npj2019}.
Each family is indexed by the \(3M\) encoding bits, with each
pulse state depending only on its own bit. 
Let \(\vec n\) denote the data announced in the US protocol, i.e., Bob's
detection announcements, the sample positions, and the sample bits.
These data determine the sifted-key length
\(N_{\mathrm{sift}}^{\mathrm{US}}\) and the observed bit error rate
\(e_{\mathrm{bit}}^{\U{obs}}\).
Let \(e_{\U{ph}}\) be the phase-error rate of the sifted key. Following Ref.~\cite{liftingup2026}, we first state the result for a finite number of blocks. 
Suppose that, for every \(M\) and every \(\epsilon>0\), the US proof gives a
phase-error bound of the form
\begin{align}
\Pr\left[
e_{\U{ph}}
>
\mathcal{E}_{\U{ph}}
\left(\vec n;M,\epsilon;q_1,q_2,q_3\right)
\right]
\le
\epsilon
\label{eq:USbound_finite}
\end{align}
for every admissible family and any eavesdropping attack, where \(\epsilon\)
is an upper bound on the failure probability.
Reference~\cite{npj2019} derives such a bound in the limit \(M\to\infty\),
where statistical fluctuations become negligible and the bound takes the form
\begin{align}
e_{\U{ph}}
\le
f_{\U{ph}}
\left(
\frac{N_{\mathrm{sift}}^{\mathrm{US}}}{M},
e_{\mathrm{bit}}^{\U{obs}};
q_1,q_2,q_3
\right),
\label{eq:USbound_asym}
\end{align}
with
\begin{align}
f_{\U{ph}}(Q,e_{\mathrm{bit}};q_1,q_2,q_3)
:=
\lambda e_{\mathrm{bit}}
+
\frac{\lambda\sqrt{q_1q_3}+q_2}{Q},
\qquad
\lambda:=3+\sqrt{5}.
\label{eq:fph}
\end{align}
Note that \(f_{\U{ph}}\) is nondecreasing in each \(q_n\), so tighter
photon-number tail bounds give a tighter phase-error bound.

For the correlated protocol with \(N=3ML\) and \(L=l_c+1\),
use the same bit-choice rule and fix one purification family
\begin{align}
\ket{\Psi_{\bm{j}}}_{\bm{TR}}
:=
\bigotimes_{k=1}^{N}
\ket{\psi_{j_k\mid j_{k-1},\ldots,j_{k-l_c}}}_{T_kR_k},
\qquad
\bm{j}\in\{0,1\}^{N},
\label{eq:sourcereplacement}
\end{align}
where \(\bm{TR}:=T_1\cdots T_NR_1\cdots R_N\). Here,
$\ket{\psi_{j_k\mid j_{k-1},\ldots,j_{k-l_c}}}_{T_kR_k}$ denotes a purification of the
conditional emitted state
\(\hat{\rho}^{j_k\mid j_{k-1},\ldots,j_{k-l_c}}_{T_k}\) in
Eq.~\eqref{eq:staterho} by introducing an auxiliary purification
system \(R_k\). 
Since all purifications of a given state are related by unitaries on the
purifying system, we can choose them, for each pulse \(k\), such that
\begin{align}
\left(
\bra{\U{vac}}_{T_k}\otimes I_{R_k}
\right)
\ket{\psi_{j_k\mid j_{k-1},\ldots,j_{k-l_c}}}_{T_kR_k}
=
\sqrt{p_{\U{vac},k}^{j_k\mid j_{k-1},\ldots,j_{k-l_c}}}\,
\ket{r_k}_{R_k},
\label{eq:purification_choice}
\end{align}
where \(I_{R_k}\) is the identity on \(R_k\),
\(p_{\U{vac},k}^{j_k\mid j_{k-1},\ldots,j_{k-l_c}}
\ge p_{\mathrm{vac}}^{\U{L}}\)
is the vacuum-state emission probability on the left-hand side of
Eq.~\eqref{eq:vac}, and \(\ket{r_k}_{R_k}\) is a fixed normalized state that
is independent of the encoding bits.
That is, the vacuum components of all purified states of the \(k\)th pulse
are accompanied by the same state of \(R_k\) and have real, nonnegative
amplitudes.

For \(w\in\{1,\ldots,L\}\), let \(I_w\) be defined as in 
Eq.~\eqref{def:Iw}, and
\(I_{\overline{w}}:=\{1,\ldots,N\}\setminus I_w\) be the complement of set \(I_w\).
Write \(\bm{j}^{(w)}\) and \(\bm{z}^{(w)}\) for the bit
subsequences on \(I_w\) and \(I_{\overline{w}}\), respectively,
in increasing pulse-index order, and
\(\ket{\Psi_{\bm{j}^{(w)}\mid\bm{z}^{(w)}}}_{\bm{TR}}\)
for the corresponding global state. 
We denote by \(\vec n^{(w)}\) the data announced for group \(I_w\), i.e.,
Bob's detection announcements for the blocks of this group, its sample
positions, and its sample bits.

\par\medskip
\noindent
\textit{Entanglement-based protocol and phase-error rate.}
The phase-error rate is defined with the help of an entanglement-based
version of the protocol, which we now introduce.
Instead of choosing \(\bm j\) at random and preparing
\(\ket{\Psi_{\bm j}}_{\bm{TR}}\), Alice prepares the state
\begin{align}
\ket{\Psi}_{\bm{A}\bm{TR}}
:=
\frac{1}{\sqrt{2^{N}}}
\sum_{\bm j\in\{0,1\}^N}
\ket{\bm j}_{\bm A}\ket{\Psi_{\bm j}}_{\bm{TR}},
\label{eq:srstate}
\end{align}
where \(\bm A:=A_1\cdots A_N\) are \(N\) ancilla qubits, one for each pulse,
and obtains each bit \(j_k\) by measuring \(A_k\) in the computational basis.
This measurement gives every string \(\bm j\) with probability \(2^{-N}\) and
leaves the systems \(\bm{TR}\) in the state \(\ket{\Psi_{\bm j}}_{\bm{TR}}\),
so that the transmitted systems \(\bm T\) are in the state
\(\hat{\rho}_{\bm T}^{\bm j}\) of Eq.~\eqref{eq:staterho}, exactly as in the
actual protocol.
All other steps are those of Sec.~\ref{sec:protocol}.
The resulting {\it entanglement-based protocol} is therefore equivalent to
the actual protocol.
In it, every operation of Alice acts on her ancillas \(\bm A\), and every
operation of Bob acts on the systems \(\bm B:=B_1\cdots B_N\) that he
receives.
We denote by \(\bm A^{(w)}\) and \(\bm B^{(w)}\) the ancillas and the
received systems of the pulses in \(I_w\), respectively.

The {\it phase-error estimation protocol} is the virtual protocol of the
complementarity approach~\cite{koashi2009}.
It is identical to the entanglement-based protocol, except that, at the
sifted-key positions, Alice and Bob perform the phase-error measurements of
Ref.~\cite{npj2019} in place of the measurements that give their sifted-key
bits.
Each sifted-key position then either has a phase error or not.
We denote by \(e_{\U{ph}}^{(w)}\) the fraction of the sifted-key positions of
group \(I_w\) that have a phase error, and by \(e_{\U{ph}}\) the same
fraction for the full sifted key.
The same definitions apply to the US protocol, with \(3M\) ancillas and the
states of the US family in place of \(\ket{\Psi_{\bm j}}_{\bm{TR}}\); the
phase-error rate in Eq.~\eqref{eq:USbound_finite} is understood in this
sense.

With these definitions, consider the following two requirements.

\medskip
\begin{list}{}{
  \setlength{\leftmargin}{1.5em}
  \setlength{\rightmargin}{0pt}
  \setlength{\topsep}{0pt}
  \setlength{\partopsep}{0pt}
  \setlength{\parsep}{0pt}
  \setlength{\listparindent}{0pt}
}
\item[]
\noindent
{\it Requirement~1 (Existence of an isometry).}
For each \(w\), there exist bounds $q_1^{(w)},q_2^{(w)},q_3^{(w)}$ such that,
for every $\bm z^{(w)}$, there exist a state family on
\(\bm{S}^{(w)}:=S_1^{(w)}\cdots S_{3M}^{(w)}\)
in $\mathcal{S}_M(q_1^{(w)},q_2^{(w)},q_3^{(w)})$
and an isometry
\(V^{\bm{z}^{(w)}}:
\mathcal{H}_{\bm{S}^{(w)}}\to\mathcal{H}_{\bm{TR}}\)
satisfying
\begin{align}
\left\{
\ket{\Phi_{\bm{j}^{(w)}}^{\bm{z}^{(w)}}}_{\bm{S}^{(w)}}
\right\}_{\bm{j}^{(w)}\in\{0,1\}^{3M}}
&\in
\mathcal{S}_M(q_1^{(w)},q_2^{(w)},q_3^{(w)}),
\notag\\
V^{\bm{z}^{(w)}}
\ket{\Phi_{\bm{j}^{(w)}}^{\bm{z}^{(w)}}}_{\bm{S}^{(w)}}
&=
\ket{\Psi_{\bm{j}^{(w)}\mid\bm{z}^{(w)}}}_{\bm{TR}},
\qquad
\forall\,\bm{j}^{(w)}\in\{0,1\}^{3M}.
\label{eq:isometry}
\end{align}
For each fixed \(w\) and \(\bm{z}^{(w)}\),
consider the state families
\[
\left\{
\ket{\Phi_{\bm{j}^{(w)}}^{\bm{z}^{(w)}}}_{\bm{S}^{(w)}}
\right\}_{\bm{j}^{(w)}\in\{0,1\}^{3M}}
\quad\text{and}\quad
\left\{
\ket{\Psi_{\bm{j}^{(w)}\mid\bm{z}^{(w)}}}_{\bm{TR}}
\right\}_{\bm{j}^{(w)}\in\{0,1\}^{3M}}.
\]
We define their respective Gram matrices
\(G_{\Phi}^{\bm{z}^{(w)}}\) and
\(G_{\Psi}^{\bm{z}^{(w)}}\), whose
\((\bm{j}^{(w)},\bm{j}'^{(w)})\)-th entries are given by
\begin{equation}
\begin{aligned}
G_{\Phi}^{\bm{z}^{(w)}}
\bigl(\bm{j}^{(w)},\bm{j}'^{(w)}\bigr)
&:=
\left\langle
\Phi_{\bm{j}^{(w)}}^{\bm{z}^{(w)}}
\middle|
\Phi_{\bm{j}'^{(w)}}^{\bm{z}^{(w)}}
\right\rangle,
\\
G_{\Psi}^{\bm{z}^{(w)}}
\bigl(\bm{j}^{(w)},\bm{j}'^{(w)}\bigr)
&:=
\left\langle
\Psi_{\bm{j}^{(w)}\mid\bm{z}^{(w)}}
\middle|
\Psi_{\bm{j}'^{(w)}\mid\bm{z}^{(w)}}
\right\rangle.
\end{aligned}
\label{eq:gramPsi}
\end{equation}
The isometry condition in Eq.~\eqref{eq:isometry}
is equivalently expressed as
\begin{align}
G_{\Phi}^{\bm{z}^{(w)}}
\bigl(\bm{j}^{(w)},\bm{j}'^{(w)}\bigr)
&=
G_{\Psi}^{\bm{z}^{(w)}}
\bigl(\bm{j}^{(w)},\bm{j}'^{(w)}\bigr),
\label{eq:gramMequal}
\end{align}
for all
\(\bm{j}^{(w)},\bm{j}'^{(w)}\in\{0,1\}^{3M}\).

\medskip
\noindent
\textit{Requirement 2 (Group-wise structure of the protocol).}
The following properties hold for every \(w\in\{1,\ldots,L\}\), where all
operations are those of the entanglement-based protocol and of the
phase-error estimation protocol.
\begin{enumerate}[label=(\roman*)]
\item
\textit{Independent encoding bits.}
Alice's encoding bits \(j_1,\ldots,j_N\) are chosen independently, each with
the same distribution as in the US protocol; this corresponds to the equal
weights in Eq.~\eqref{eq:srstate}.
Hence, for every fixed complementary string \(\bm z^{(w)}\), the bits
\(\bm j^{(w)}\) are distributed as the encoding bits of the \(M\)-block US
protocol.
\item
\textit{Each group is processed separately and in the same way as in the US protocol.}
Relabel the pulses of group \(I_w\), whose indices are
\(w,w+L,\ldots,w+(3M-1)L\), as \(1,2,\ldots,3M\) in the order in which they
are emitted, so that the pulse with index \(w+(r-1)L\) becomes the \(r\)th pulse of the group.
The group then has the form of a \(3M\)-pulse train, which we divide into
\(M\) consecutive three-pulse blocks, as in the US protocol.
Every operation that Alice and Bob perform to determine the announced data
\(\vec n^{(w)}\) of this group, its sifted-key bits, or its phase errors
satisfies the following three conditions:
\begin{enumerate}[label=(\alph*)]
    \item It acts only on the systems \(\bm A^{(w)}\) and \(\bm B^{(w)}\) of
    group \(I_w\), possibly together with local randomness (e.g., for
    choosing the sample positions).
    \item It does not depend on any data, measurement outcome, or randomness
    of the other groups; in particular, it does not depend on
    \(\bm z^{(w)}\).
    \item It coincides with the corresponding operation of the \(M\)-block US
    DPS protocol of Ref.~\cite{npj2019}, with the \(r\)th ancilla and the
    \(r\)th received pulse of the group in place of those of the US protocol.
    This applies to the measurements, detection-acceptance rules, public
    announcements, key-bit assignments, sampling and sifting procedures, and
    phase-error measurements, including the criterion for a phase error.
\end{enumerate}

\item
\textit{Concatenated sifted key.}
The sifted key of the full protocol is the concatenation of the sifted keys
of the \(L\) groups, so that its phase-error rate is
\begin{align}
e_{\U{ph}}
=
\frac{\sum_{w=1}^{L}N_{\mathrm{sift}}^{(w)}e_{\U{ph}}^{(w)}}
{N_{\mathrm{sift}}},
\qquad
N_{\mathrm{sift}}:=\sum_{w=1}^{L}N_{\mathrm{sift}}^{(w)}.
\label{eq:ephconcat}
\end{align}
\end{enumerate}
\end{list}
\medskip

\begin{pro}[Phase-error bound for DPS QKD with correlated sources]
\label{pro:lifting}
Suppose that the US bound in Eq.~\eqref{eq:USbound_finite} holds and that
Requirements~1 and~2 are fulfilled.
Then, for any eavesdropping attack on the CS protocol, every \(\epsilon>0\),
and every \(w\in\{1,\ldots,L\}\),
\begin{align}
\Pr\left[
e_{\U{ph}}^{(w)}>\mathcal{E}_{\U{ph}}^{(w)}
\right]
\le\epsilon,
\qquad
\mathcal{E}_{\U{ph}}^{(w)}
:=
\mathcal{E}_{\U{ph}}
\left(
\vec n^{(w)};M,\epsilon;
q_1^{(w)},q_2^{(w)},q_3^{(w)}
\right),
\label{eq:groupbound_finite}
\end{align}
and the phase-error rate \(e_{\U{ph}}\) of the full sifted key satisfies
\begin{align}
\Pr\left[
e_{\U{ph}}
>
\frac{
\sum_{w=1}^{L}
N_{\mathrm{sift}}^{(w)}\mathcal{E}_{\U{ph}}^{(w)}
}{
N_{\mathrm{sift}}
}
\right]
\le
L\epsilon.
\label{eq:CSbound_finite}
\end{align}
Here, groups with \(N_{\mathrm{sift}}^{(w)}=0\) do not contribute to the
sums, and no key is generated if \(N_{\mathrm{sift}}=0\).
\end{pro}

Proposition~\ref{pro:lifting} is Theorem~2 of Ref.~\cite{liftingup2026} with
its structural assumptions stated explicitly, and its proof follows the same
steps.
For completeness, we give the proof in Appendix~\ref{app:lifting}, indicating
where each requirement is used.

\par\medskip
\noindent
\textit{Asymptotic form.}
In this work, we evaluate Proposition~\ref{pro:lifting} with the US bound of
Ref.~\cite{npj2019} in its explicit form, Eq.~\eqref{eq:USbound_asym}.
In the limit \(M\to\infty\), Eq.~\eqref{eq:groupbound_finite} then becomes, for any eavesdropping attack and every group with \(N_{\mathrm{sift}}^{(w)}>0\),
\begin{align}
e_{\U{ph}}^{(w)}
\le
e_{\U{ph}}^{\U{U},(w)}
:=
f_{\U{ph}}
\left(
Q^{(w),\U{obs}},
e_{\mathrm{bit}}^{(w),\U{obs}};
q_1^{(w)},q_2^{(w)},q_3^{(w)}
\right),
\label{eq:groupbound_asym}
\end{align}
where \(f_{\U{ph}}\) is the function defined in Eq.~\eqref{eq:fph} and
\(Q^{(w),\U{obs}}=N_{\mathrm{sift}}^{(w)}/M\) is the observed sifted-key rate
of group \(I_w\) defined in Eq.~\eqref{def:qwobs}. 
Consequently, for
\(N_{\mathrm{sift}}>0\),
the phase-error rate $e_{\U{ph}}$ of the full correlated-source protocol
satisfies
\begin{align}
e_{\U{ph}}
\le
\frac{
\sum_{w=1}^{L}
N_{\mathrm{sift}}^{(w)}e_{\U{ph}}^{\U{U},(w)}
}{
N_{\mathrm{sift}}
},
\label{eq:CSbound_asym}
\end{align}
with zero-sifted-key groups omitted from the numerator.

\par\medskip
\noindent
\textit{Note on the treatment of mixed states and the purifying system.}
As indicated in Eq.~\eqref{eq:staterho}, the emitted state
of system \(T_k\) is generally mixed, and our goal
is to prove security for mixed correlated sources.
Requirement~1, however, is formulated in terms of
families of pure states. 
For the actual mixed correlated state family on \(\bm{T}\),
we therefore choose and fix one family of purifications on
\(\bm{TR}=T_1\cdots T_N R_1\cdots R_N\),
as in Eqs.~\eqref{eq:sourcereplacement}
and~\eqref{eq:purification_choice}. 
For each group \(w\) and each fixed choice \(\bm{z}^{(w)}\)
of the encoding bits in the complementary groups, we construct
a pure uncorrelated state family satisfying
Assumptions~\ref{ass:tensor}--\ref{ass:pn123}.
The phase-error-rate bound established in the original DPS
security proof applies to each such pure state family.
We then show that for any $w$ and for any $\bm{z}^{(w)}$ 
there exists an isometry \(V^{\bm{z}^{(w)}}\)
that maps this pure uncorrelated state family to 
the conditional family
\(\left\{
\ket{\Psi_{\bm{j}^{(w)}\mid\bm{z}^{(w)}}}_{\bm{TR}}
\right\}_{\bm{j}^{(w)}\in\{0,1\}^{3M}}\),
which is defined using the fixed purifications, chosen above. 
Thus, the output system of \(V^{\bm{z}^{(w)}}\)
is \(\bm{TR}\).

We then apply Proposition~\ref{pro:lifting} by regarding
\(\bm{TR}\) as the enlarged transmitted system.
Under Assumption~\ref{ass:A1}, only \(\bm{T}\) is accessible
to Eve in the actual correlated-source protocol,
while \(\bm{R}\) is kept inside Alice's laboratory.
Nevertheless, any attack on \(\bm{T}\) can be regarded
as an attack on \(\bm{TR}\) that first traces out \(\bm{R}\)
and then applies the same attack to \(\bm{T}\).
In this enlarged scenario, the output system of
\(V^{\bm{z}^{(w)}}\) coincides with the input system of
Eve's attack, allowing our result to be applied directly.
Consequently, security against arbitrary attacks on
\(\bm{TR}\) implies security in the actual mixed
correlated-source protocol, in which Eve has access
only to \(\bm{T}\).

We stress that this enlargement does not make our analysis pessimistic.
To see this, consider a source that emits the pure states in
Eq.~\eqref{eq:sourcereplacement} in full, i.e., whose \(k\)th transmitted
system is \(T_kR_k\).
With the choice in Eq.~\eqref{eq:purification_choice}, this source satisfies
our assumptions with the same parameters as the actual one: it has the
product structure of Assumption~\ref{ass:A1} with the same \(l_c\), and it
satisfies Eq.~\eqref{eq:vac} with the same \(p_{\mathrm{vac}}^{\U{L}}\),
where \(\ket{\U{vac}}_{T_k}\ket{r_k}_{R_k}\) plays the role of the vacuum
state of the \(k\)th pulse.
Since it is pure, it has no purifying system, and Eve can act on everything that
it emits, i.e., on \(\bm{TR}\).
As our analysis uses no information about the source other than \(l_c\)
and \(p_{\mathrm{vac}}^{\U{L}}\), it must cover this source in any case.
Thus, granting Eve access to \(\bm R\) changes neither the phase-error
bound nor the resulting key rate.

To apply Proposition~\ref{pro:lifting}, it suffices to verify
that the two requirements are satisfied.
We verify the first in Sec.~\ref{sec:reuirement1}
and the second in Sec.~\ref{sec:reuirement2}.

\subsection{Verification of Requirement~1}
\label{sec:reuirement1}
\subsubsection{Admissibility conditions defining
\(\mathcal{S}_M(q_1^{(w)},q_2^{(w)},q_3^{(w)})\)}
\label{sec:reuirement}
Here, we specify the admissibility conditions defining \(\mathcal{S}_M\).
Recall that
\(
\mathcal{S}_M
\left(
q_1^{(w)},q_2^{(w)},q_3^{(w)}
\right)
\)
denotes the admissibility set for the \(M\)-block (\(3M\)-pulse) US of Ref.~\cite{npj2019}.
The proof in Ref.~\cite{npj2019} does not require the
independently prepared blocks to be identically distributed,
provided that the source assumptions hold for every block with common photon-number bounds \(q_n^{(w)}\).
That is,
\(\mathcal{S}_M(q_1^{(w)},q_2^{(w)},q_3^{(w)})\) consists of all pure
uncorrelated DPS source families satisfying the source assumptions of
Ref.~\cite{npj2019}, namely,
\begin{enumerate}[label=(S\arabic*)]
    \item
    \label{ass:tensor}
    The global emitted state is a tensor product of \(3M\) single-pulse
    states, and the \(r\)th pulse state, with \(1\le r\le 3M\), depends
    only on the corresponding encoding bit.

    \item
    \label{ass:vacuum}
    For every pulse, the purifications of the two states
    associated with bits 0 and 1 are chosen so that their projections
    onto the vacuum subspace of the transmitted system coincide,
    including phase.

    \item
    \label{ass:pn123}
    For every encoding-bit string and each of the \(M\)
    nonoverlapping three-pulse blocks, the probability that the total
    photon number emitted in the block is at least \(n\) is at most
    \(q_n^{(w)}\), for \(n\in\{1,2,3\}\).
\end{enumerate}

\subsubsection{Gram matrix for the correlated source}
Here, we calculate the Gram matrix defined in Eq.~(\ref{eq:gramPsi}) for the conditional CS family. 
For a fixed $w\in\{1,...,L\}$ and $\bm{z}^{(w)}$, 
the state $\ket{\Psi_{\bm{j}^{(w)}|\bm{z}^{(w)}}}_{\bm{TR}}$
of all $N$ pulses and their purifying systems is written as
\begin{align}
|\Psi_{\bm{j}^{(w)}|\bm{z}^{(w)}}\rangle_{\bm{TR}}
&=
\ket{\Omega^{\bm{z}^{(w)}}}\otimes
\bigotimes_{k\in I_w}
\underbrace{
\bigotimes_{r=0}^{\min(l_c,N-k)}
|\psi_{j_{k+r}|j_{k+r-1},\ldots,j_{k+r-l_c}}\rangle_
{T_{k+r}R_{k+r}}
}_{=:\ket{\Psi_{k,j_k}^{\bm{z}^{(w)}}}},
\label{eq:psiTR}
\end{align}
where 
$
\ket{\Omega^{\bm{z}^{(w)}}}
:=
\bigotimes_{t=1}^{w-1}
|\psi_{j_t|j_{t-1},\ldots,j_{t-l_c}}\rangle_{T_tR_t}$ 
is the normalized state of the initial pulses $1,\ldots,w-1$.
This state is fixed by $\bm{z}^{(w)}$ and is independent of
$\bm{j}^{(w)}$.
Consequently, it contributes a factor of unity to every inner
product defining the Gram matrix of the conditional family.
The upper limit $\min(l_c,N-k)$ accounts for the possible
truncation at the end of the pulse train, so that each
$\ket{\Psi_{k,j_k}^{\bm{z}^{(w)}}}$ contains at most $L=l_c+1$
pulse systems. 
Here, on the right-hand side of Eq.~\eqref{eq:psiTR}, $j_k=z_k$ for $k\in I_{\overline{w}}$. 
The tensor-product state $\ket{\Psi_{k,j_k}^{\bm{z}^{(w)}}}$ represents at most \(L\) consecutive pulses, 
where \(j_k\) is the only free parameter. 
Using this tensor-product decomposition, the $(\bm{j}^{(w)},\bm{j}'^{(w)})$-th entry of the Gram matrix for the correlated state
$G_\Psi^{\bm{z}^{(w)}}(\bm{j}^{(w)},\bm{j}'^{(w)})
=
\left\langle
\Psi_{\bm{j}^{(w)}|\bm{z}^{(w)}}
\middle|
\Psi_{\bm{j}'^{(w)}|\bm{z}^{(w)}}
\right\rangle_{\bm{TR}}$ is calculated as
\begin{align}
G_\Psi^{\bm{z}^{(w)}}(\bm{j}^{(w)},\bm{j}'^{(w)})
=
\prod_{k\in I_w}M_k^{\bm{z}^{(w)}}(j_k,j'_k),
\label{eq:GPsi}
\end{align}
with
\[
M_k^{\bm{z}^{(w)}}(b,b')
:=
\left\langle
\Psi_{k,b}^{\bm{z}^{(w)}}
\middle|
\Psi_{k,b'}^{\bm{z}^{(w)}}
\right\rangle .
\]
Since \(b,b'\in\{0,1\}\), the local Gram matrix $M_k^{\bm{z}^{(w)}}$ is a \(2\times2\)
matrix. By introducing
\begin{align}
\kappa_k^{\bm{z}^{(w)}}
:=
M_k^{\bm{z}^{(w)}}(0,1),
\label{eq:defkappa}
\end{align}
we can write
\begin{align}
M_k^{\bm{z}^{(w)}}
=
\begin{pmatrix}
1 & \kappa_k^{\bm{z}^{(w)}}\\
(\kappa_k^{\bm{z}^{(w)}})^* & 1
\end{pmatrix}.
\label{eq:McoPsi}
\end{align}
Recall from Eq.~\eqref{eq:purification_choice} that, for each physical pulse \(k\), the purifications are fixed such that the vacuum components of all purified states are accompanied by the same normalized state \(\ket{r_k}_{R_k}\) and have real, nonnegative amplitudes.
Hence, 
for any two such purifications \(\ket{\psi}\) and \(\ket{\phi}\) at the same physical pulse, the vacuum-probability lower bound in Eq.~\eqref{eq:vac}, together with the triangle and Cauchy-Schwarz inequalities applied to their vacuum and nonvacuum components, gives 
$\left|
\braket{\psi|\phi}-p_{\mathrm{vac}}^{\mathrm L}
\right|
\le
1-p_{\mathrm{vac}}^{\mathrm L}$. 
For later use in bounding \(\kappa_k^{\bm z^{(w)}}\),
we rewrite this inequality in the equivalent form
\begin{align}
\left|1-\braket{\psi|\phi}\right|^2
\le
\frac{1-p_{\mathrm{vac}}^{\mathrm L}}
{p_{\mathrm{vac}}^{\mathrm L}}
\left(1-\left|\braket{\psi|\phi}\right|^2\right).
\label{eq:derivedpsiphi}
\end{align}
For each fixed \(w\), \(\bm z^{(w)}\), and \(k\in I_w\), the overlap \(\kappa_k^{\bm z^{(w)}}\) is the product of at most \(L\) 
such inner products, corresponding to the physical pulses indexed by \(k,\ldots,\min(k+l_c,N)\).

\subsubsection{Construction of the admissible uncorrelated source}
Here, for each fixed \(\bm z^{(w)}\), we construct an admissible uncorrelated
source family
\begin{align}
\left\{
\ket{\Phi_{\bm{j}^{(w)}}^{\bm{z}^{(w)}}}_{\bm{S}^{(w)}}
\right\}_{\bm{j}^{(w)}\in\{0,1\}^{3M}}
&\in
\mathcal{S}_M(q_1^{(w)},q_2^{(w)},q_3^{(w)}),
\end{align}
whose Gram matrix coincides with that of the corresponding correlated source family given by Eq.~(\ref{eq:GPsi}). 
Note that although the construction has the same form for all 
\(\bm z^{(w)}\), the resulting source family may depend on
\(\bm z^{(w)}\) through the parameter \(\kappa_k^{\bm{z}^{(w)}}\).

For each \(k\in I_w\), we seek normalized states of the form
\begin{align}
|\phi_{k,0}^{\bm z^{(w)}}\rangle
=
\sqrt{p_k^{\bm z^{(w)}}}|\mathrm{vac}\rangle
+
\sqrt{1-p_k^{\bm z^{(w)}}}|1\rangle,~~
|\phi_{k,1}^{\bm z^{(w)}}\rangle
=
\sqrt{p_k^{\bm z^{(w)}}}|\mathrm{vac}\rangle
+
\sqrt{1-p_k^{\bm z^{(w)}}}
\,\gamma_k^{\bm z^{(w)}}|1\rangle,
\label{eq:nocorrelationstate}
\end{align}
where \(|1\rangle\) is an arbitrarily chosen normalized 
state in the one-photon subspace of the fictitious source. 
For \(\kappa_k^{\bm z^{(w)}}\ne1\), normalization and the required overlap impose 
$|\gamma_k^{\bm z^{(w)}}|=1$ and
\begin{align}
\expect{\phi_{k,0}^{\bm z^{(w)}}|\phi_{k,1}^{\bm z^{(w)}}}=
p_k^{\bm z^{(w)}}
+
(1-p_k^{\bm z^{(w)}})\gamma_k^{\bm z^{(w)}}
=\kappa_k^{\bm z^{(w)}},
\label{eq:requiredoverlap}
\end{align}
respectively. Hence,
$
|\kappa_k^{\bm z^{(w)}}-p_k^{\bm z^{(w)}}|
=
1-p_k^{\bm z^{(w)}},
$
which gives
\begin{align}
p_k^{\bm z^{(w)}}
=
\frac{1-|\kappa_k^{\bm z^{(w)}}|^2}{2(1-\operatorname{Re}\kappa_k^{\bm z^{(w)}})},
\qquad
s_k^{\bm z^{(w)}}:=1-p_k^{\bm z^{(w)}}
=\frac{|1-\kappa_k^{\bm z^{(w)}}|^2}{2(1-\operatorname{Re}\kappa_k^{\bm z^{(w)}})},
\qquad
\gamma_k^{\bm z^{(w)}}
=
\frac{\kappa_k^{\bm z^{(w)}}-p_k^{\bm z^{(w)}}}{s_k^{\bm z^{(w)}}}.
\label{eq:defsk}
\end{align}
Since \(|\kappa_k^{\bm z^{(w)}}|\le1\) by Eq.~(\ref{eq:defkappa}) and \(\kappa_k^{\bm z^{(w)}}\ne1\), we have \(0\le p_k^{\bm z^{(w)}}<1\). 
For \(\kappa_k^{\bm z^{(w)}}=1\), we set
$
\bigl(
p_k^{\bm z^{(w)}},
s_k^{\bm z^{(w)}},
\gamma_k^{\bm z^{(w)}}
\bigr):=(1,0,1),
$
so that both states are vacuum.

We define the uncorrelated state family by
\begin{align}
|\Phi_{\bm{j}^{(w)}}^{\bm{z}^{(w)}}\rangle
=
\bigotimes_{k\in I_w}
|\phi_{k,j_k}^{\bm z^{(w)}}\rangle,
\label{eq:productPhi}
\end{align}
and its Gram matrix is written as
\[
G_\Phi^{\bm{z}^{(w)}}(\bm{j}^{(w)},\bm{j}'^{(w)})
:=
\left\langle
\Phi_{\bm{j}^{(w)}}^{\bm{z}^{(w)}}
\middle|
\Phi_{\bm{j}'^{(w)}}^{\bm{z}^{(w)}}
\right\rangle
=\prod_{k\in I_w}
\langle
\phi_{k,j_k}^{\bm z^{(w)}}
|
\phi_{k,j'_k}^{\bm z^{(w)}}
\rangle.
\]
Using Eq.~(\ref{eq:requiredoverlap}), the local Gram matrix of
\(\{|\phi_{k,0}^{\bm z^{(w)}}\rangle,|\phi_{k,1}^{\bm z^{(w)}}\rangle\}\) is
\begin{align}
    \begin{pmatrix}
1 & \kappa_k^{\bm{z}^{(w)}}\\
(\kappa_k^{\bm{z}^{(w)}})^* & 1
\end{pmatrix},
\label{eq:gramnocorrelation}
\end{align}
and from Eqs.~(\ref{eq:GPsi}) and (\ref{eq:McoPsi}), we have
\[
G_\Phi^{\bm{z}^{(w)}}(\bm{j}^{(w)},\bm{j}'^{(w)})
=
G_\Psi^{\bm{z}^{(w)}}(\bm{j}^{(w)},\bm{j}'^{(w)})
\]
for all \(\bm{j}^{(w)}\) and \(\bm{j}'^{(w)}\). This establishes the required Gram-matrix equality
in Eq.~\eqref{eq:gramMequal}.

We now verify that the constructed uncorrelated source family satisfies Assumptions~\ref{ass:tensor}--\ref{ass:pn123} stated in Sec.~\ref{sec:reuirement}. 
The first assumption is trivially satisfied, since this source family has a 
product form by construction, as shown in Eq.~\eqref{eq:productPhi}. 
The second assumption also holds, since the projections
of the two states onto the vacuum subspace coincide, including phase.
Indeed, Eq.~\eqref{eq:nocorrelationstate} shows that
\(|\phi_{k,0}^{\bm z^{(w)}}\rangle\) and
\(|\phi_{k,1}^{\bm z^{(w)}}\rangle\) 
have the same real and nonnegative vacuum amplitude
\(\sqrt{p_k^{\bm z^{(w)}}}\). 
To verify the third assumption, we use the following uniform
upper bound on \(s_k^{\bm z^{(w)}}\) defined in Eq.~\eqref{eq:defsk}:
\begin{align}
s_k^{\bm z^{(w)}}
\le
s_{l_c}^{\mathrm U}
:=
\frac{
L(1-p_{\mathrm{vac}}^{\mathrm L})
}{
p_{\mathrm{vac}}^{\mathrm L}
+
L(1-p_{\mathrm{vac}}^{\mathrm L})
}.
\label{eq:sUlc}
\end{align}
This bound holds uniformly for every \(w\),
every \(k\in I_w\), and every complementary bit string
\(\bm z^{(w)}\). The proof is given in Appendix~\ref{app:bounds}. 
Since each state \(\ket{\phi_{k,j_k}^{\bm{z}^{(w)}}}\) has support only on the vacuum and 
single-photon subspaces, the event that the total photon number in three
consecutive pulses is at least one is the complement of the event that all
three pulses are in the vacuum state. 
Similarly, the event that the total photon number is at least two is 
equivalent to the event that at least two of the three pulses contain one
photon, while the event that the total photon number is at least three
occurs only when all three pulses contain one photon.
Since the pulses of the US are independent and the single-photon emission
probability of each pulse is upper-bounded by \(s_{l_c}^{\U{U}}\), we
obtain
\begin{align}
q_1^{(w)}&=1-(1-s^{\U{U}}_{l_c})^3=:q_1^{\U{U}},
\label{eq:q1}
\\
q_2^{(w)}&=3(s^{\U{U}}_{l_c})^2-2(s^{\U{U}}_{l_c})^3=:q_2^{\U{U}},
\label{eq:q2}
\\
q_3^{(w)}&=(s^{\U{U}}_{l_c})^3=:q_3^{\U{U}}.
\label{eq:q3}
\end{align}
With these $\{q_n^{(w)}\}_{n=1,2,3}$, 
$\left\{
\ket{\Phi_{\bm{j}^{(w)}}^{\bm{z}^{(w)}}}_{\bm{S}^{(w)}}
\right\}_{\bm{j}^{(w)}\in\{0,1\}^{3M}}
\in
\mathcal{S}_M(q_1^{(w)},q_2^{(w)},q_3^{(w)})$ 
holds, and by combining this with $G_\Phi^{\bm{z}^{(w)}}=G_\Psi^{\bm{z}^{(w)}}$, we verify 
Requirement~1 for every \(w\in\{1,...,L\}\) and every fixed string \(\bm{z}^{(w)}\).

\subsection{Verification of Requirement~2}
\label{sec:reuirement2}
We now verify Requirement~2 for the protocol in Sec.~\ref{sec:protocol}.

\textit{Requirement~2(i).}
Alice chooses \(\bm j\in\{0,1\}^N\) uniformly at random.
Her \(N\) encoding bits are therefore independent and uniformly distributed, as in the US protocol.

\textit{Requirement~2(ii).}
With the relabeling of Requirement~2(ii), the blocks \((k,k+L,k+2L)\) with
\(k\in K_w\) of Assumption~\ref{ass:B3} become the consecutive blocks
\((1,2,3)\), \((4,5,6)\), and so on.
We now go through the operations that Alice and Bob perform on this group.

First, consider Bob's measurement.
His \(L\)-pulse-delay MZI interferes pulse \(k\) with pulse \(k+L\).
These two pulses belong to the same group, and they are consecutive in it: if pulse \(k\) is the \(r\)th pulse of the group, then pulse \(k+L\) is the \((r+1)\)th.
The MZI therefore never mixes pulses of different groups, and it acts on each
group as a one-pulse-delay MZI.
As a result, each detection time slot belongs to exactly one group, and
Bob's measurement on the whole pulse train is a product of \(L\) separate
measurements, the \(w\)th of which acts only on \(\bm B^{(w)}\).
Since Bob's beam splitters and detectors satisfy the assumptions of
Ref.~\cite{npj2019}, each of these measurements coincides with Bob's
measurement in the US protocol.

Second, consider the detected events and the raw key bits.
Steps (P2) and (P3) of Sec.~\ref{sec:protocol} define them block by block: a detected event and Bob's
raw key bit depend only on the two detection slots inside one block, and
Alice's raw key bit depends only on the encoding bits of two pulses of that
block, which in the entanglement-based protocol she obtains by measuring the
ancillas of these pulses.
Since each block lies within one group, these steps involve only the pulses,
detection slots, and ancillas of that group, and, with the relabeling above,
they are the steps of the US protocol.

Third, consider sampling and sifting.
Each raw-key position is selected as a sample position at random and independently of all other positions.
The sample bits are announced and discarded, and the remaining bits of the group form its sifted key.
This is exactly the US procedure for obtaining the sifted key, and it is applied to
each group independently of the other groups.

Fourth, in the phase-error estimation protocol, Alice and Bob apply the phase-error
measurements of the US proof~\cite{npj2019} to the ancillas and received
pulses of each group, with the same criterion for a phase error.
These measurements are defined for the same detected events as above, and
they act on no system of another group.

In summary, every operation listed above acts only on systems of one group, does not depend on data of the other groups, and is the same as in the US protocol.
These are conditions (a), (b), and (c) of Requirement~2(ii).
In particular, the operations do not depend on \(\bm{z}^{(w)}\), and \(N_{\mathrm{sift}}^{(w)}\), \(e_{\mathrm{bit}}^{(w),\U{obs}}\), and \(e_{\U{ph}}^{(w)}\) are defined in the same way as their US counterparts.

\textit{Requirement~2(iii).}
The sifted key is formed by concatenating the sifted keys of all groups.
The number of phase errors in the full sifted key is therefore the sum of the numbers of phase errors in the \(L\) groups, which gives Eq.~\eqref{eq:ephconcat}.

This establishes Requirement~2.

\subsection{Upper bound on the phase-error rate}
\label{sec:ephbound}
Having verified Requirements~1 and~2, we can apply
Proposition~\ref{pro:lifting} in its asymptotic form. 
With the tail bounds in Eqs.~\eqref{eq:q1}--\eqref{eq:q3}, which are the same
for every group, Eqs.~\eqref{eq:groupbound_asym} and~\eqref{eq:fph} give, for
each group \(I_w\),
\begin{align}
e_{\U{ph}}^{\U{U},(w)}
=
\lambda e_{\rm bit}^{(w),\U{obs}}
+
\frac{
\lambda\sqrt{q_1^{\U{U}} q_3^{\U{U}}}
+
q_2^{\U{U}}
}{
Q^{(w),\U{obs}}
}.
\label{eq:ephuncorrelatd}
\end{align}
Here, \(e_{\rm bit}^{(w),\U{obs}}\) and \(Q^{(w),\U{obs}}\) are the quantities
observed for group \(I_w\) in the actual protocol, and the \(q_n^{\U{U}}\)
depend on the source only through \(l_c\) and \(p_{\mathrm{vac}}^{\U{L}}\).
By Eq.~\eqref{eq:CSbound_asym}, the phase-error rate of the full sifted key
is then upper-bounded by
\begin{align}
e_{\rm ph}^{\U{U}}:=
\frac{
\sum_{w=1}^{L}
N^{(w)}_{\U{sift}}
e_{\U{ph}}^{\U{U},(w)}
}{
N_{\rm sift}
}.
\label{eq:ephU}
\end{align}

\section{Simulation of the key rate}
\label{sec:simulation}
In this section, we numerically evaluate the secret key rate
of DPS QKD for both uncorrelated and correlated sources
and compare the results with the benchmark of
Refs.~\cite{npj2019,2020dpspra}.
For each group \(I_w\), let \(Q^{(w),\U{obs}}\) denote
the observed sifted-key rate per emitted block, as defined
in Eq.~\eqref{def:qwobs}.
The asymptotic secret key rate per emitted pulse is
\begin{align}
    R
    =
    \frac{\sum_{w=1}^{L} Q^{(w),\U{obs}}}{3L}
    \left[
        1
        -
        f_{\mathrm{EC}}
        -
        h\!\left(e^{\U{U}}_{\U{ph}}\right)
    \right],
    \label{eq:keyrate_sim}
\end{align}
where \(f_{\mathrm{EC}}\) is the error-correction cost
per sifted bit,
\(e^{\U{U}}_{\U{ph}}\) is the upper bound on the phase-error
rate of the full sifted key, and \(h(x)\) is the binary
entropy function for \(0\le x\le 1/2\) and equals \(1\)
for \(x>1/2\).

The full-key phase-error bound is obtained by weighting
the group-wise bounds by the corresponding sifted-key lengths.
For the simulations, we use a stationary model with the
same source, channel, and detection parameters for every group.
The groups are therefore equivalent up to a temporal shift.
Accordingly, for all \(w\in\{1,\ldots,L\}\), we set
\[
    Q^{(w),\U{obs}} = Q,
    \qquad
    e_{\mathrm{bit}}^{(w),\U{obs}} = e_{\mathrm{bit}}.
\]
We neglect statistical fluctuations in estimating the bit
error rate from the sample bits and assume ideal error correction,
so that \(f_{\mathrm{EC}}=h(e_{\mathrm{bit}})\). 
For all numerical curves, we consider coherent laser pulses
with a fixed mean photon number \(\mu\).
Let \(\eta\) denote the overall channel transmittance,
including the detection efficiency of Bob's detectors.
As in Ref.~\cite{npj2019}, we take the asymptotic detection
rate per block to be \(Q=2\eta\mu e^{-2\eta\mu}\)
and fix \(e_{\mathrm{bit}}=0.01\).

\begin{figure*}[t]
    \centering
    \includegraphics[width=12.5cm]{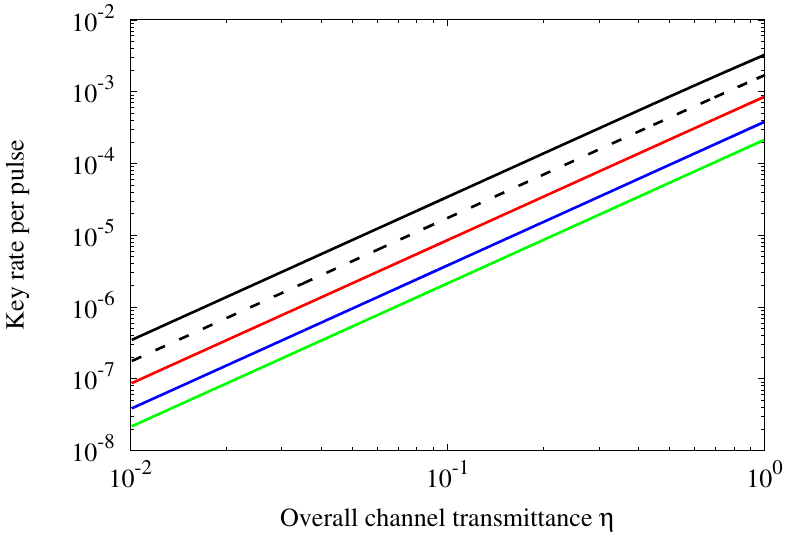}
    \caption{
    Simulated secret key rate per emitted pulse for DPS QKD
    at \(e_{\mathrm{bit}}=1\%\).
    The black solid line shows the result of our analysis
    for \(l_c=0\), while the red, blue, and green solid lines
    show the results for \(l_c=1,2,3\), respectively.
    The black dashed line shows the common benchmark of Refs.~\cite{npj2019,2020dpspra} for fixed-intensity coherent pulses. 
    For each curve, the mean photon number \(\mu\) is optimized at each value of the overall channel transmittance \(\eta\).}
    \label{fig:keyrate}
\end{figure*}

The two analyses use different photon-number tail bounds
in the phase-error estimation.
For the uncorrelated coherent-state benchmark of
Ref.~\cite{npj2019}, the total photon number of a three-pulse
block follows a Poisson distribution with mean \(3\mu\),
giving
\begin{align}
    q_n^{\mathrm{Pois}}
    :=
    \sum_{\nu=n}^{\infty}
    e^{-3\mu}
    \frac{(3\mu)^\nu}{\nu!},
    \qquad
    n=1,2,3.
    \label{eq:q_coh}
\end{align}
For the fixed-intensity coherent pulses considered here, both encoding states have vacuum probability \(e^{-\mu}\). Taking \(e^{-\mu}\) as both the lower and upper bound for each bit value gives \(t=0\) in Ref.~\cite{2020dpspra}. Its phase-error bound then reduces to that of Ref.~\cite{npj2019}, so the black dashed curve in Fig.~\ref{fig:keyrate} represents both references. 
On the other hand, our analysis uses only the lower bound
\(p_{\mathrm{vac}}^{\mathrm L}=e^{-\mu}\)
to obtain photon-number tail bounds for the constructed
admissible US family. 
Substituting this lower bound into Eq.~\eqref{eq:sUlc} gives

\begin{align}
    s^{\mathrm U}_{l_c}
    =
    \frac{
        (l_c+1)(1-e^{-\mu})
    }{
        e^{-\mu}
        +(l_c+1)(1-e^{-\mu})
    }.
    \label{eq:sUlc_sim}
\end{align}
The corresponding bounds
\(q_1^{\U{U}},q_2^{\U{U}},q_3^{\U{U}}\)
then follow from Eqs.~\eqref{eq:q1}--\eqref{eq:q3}.
Under the symmetric setting above,
Eq.~\eqref{eq:ephuncorrelatd} gives the same phase-error
bound for every group and hence for the full sifted key:
\[
    e^{\U{U}}_{\U{ph}}
    =
    \lambda e_{\mathrm{bit}}
    +
    \frac{
        \lambda\sqrt{q_1^{\U{U}}q_3^{\U{U}}}
        +q_2^{\U{U}}
    }{Q},
    \qquad
    \lambda=3+\sqrt{5}.
\]
The benchmark of Ref.~\cite{npj2019} is evaluated using
the same expression with the US tail bounds replaced by
the Poissonian tail probabilities in Eq.~\eqref{eq:q_coh}. 
For our analysis, substituting
Eqs.~\eqref{eq:q1}--\eqref{eq:q3}
into the above phase-error bound and writing
\(s:=s_{l_c}^{\mathrm U}\), we obtain
\begin{align}
    e^{\U{U}}_{\U{ph}}
    =
    \lambda e_{\mathrm{bit}}
    +
    \frac{s^2}{Q}
    \left[
        \lambda\sqrt{3-3s+s^2}+3-2s
    \right].
    \label{eq:eph_sim_s}
\end{align}
For \((l_c+1)\mu\ll1\),
Eq.~\eqref{eq:sUlc_sim} gives
\(s\simeq(l_c+1)\mu\), so the source-dependent term
in Eq.~\eqref{eq:eph_sim_s} is approximately
\((\lambda\sqrt{3}+3)(l_c+1)^2\mu^2/Q\).
Thus, for fixed \(\mu\) and \(\eta\) in this regime,
this contribution grows approximately as \((l_c+1)^2\).

With the common detection rate and ideal error correction,
Eq.~\eqref{eq:keyrate_sim} becomes
\[
    R
    =
    \frac{Q}{3}
    \left[
        1
        -
        h(e_{\mathrm{bit}})
        -
        h\!\left(e^{\U{U}}_{\U{ph}}\right)
    \right].
\]
For each value of \(\eta\), we optimize \(R\) over \(\mu\)
separately for the benchmark and for each correlation length
in our analysis.

Figure~\ref{fig:keyrate} shows positive key rates for
\(l_c=0,1,2,3\), with the rate decreasing as the correlation
length increases.
For \(l_c=0\), our result (black solid line) lies above
the benchmark of Refs.~\cite{npj2019,2020dpspra} 
(black dashed line), 
while requiring less source characterization.
In this case, \(s_0^{\mathrm U}=1-e^{-\mu}\), so
\(q_1^{\U{U}}=q_1^{\mathrm{Pois}}\), whereas
\(q_2^{\U{U}}\) and \(q_3^{\U{U}}\) are smaller than their
Poissonian counterparts for \(\mu>0\).
This improvement arises because our construction yields
an isometrically equivalent US family with at most one
photon per pulse as shown in Eq.~\eqref{eq:nocorrelationstate}. 
Contributions from multiple photons occupying a single pulse,
which are included in the Poissonian tails, are absent
from these US bounds.
The tighter tail bounds yield a tighter phase-error bound
and hence a higher key rate.

As a practical example, assume a detector quantum efficiency
of \(90\%\)~\cite{marsili2013} and a fiber loss of
\(0.2\,\mathrm{dB/km}\).
The point \((\eta,R)\simeq(3.43\times10^{-2},10^{-6})\)
on the \(l_c=1\) curve corresponds to a fiber distance
of approximately \(70\,\mathrm{km}\).
At a pulse repetition rate of \(1\,\mathrm{GHz}\),
this gives approximately
\(10^9\times10^{-6}\times3600=3.6\times10^6\)
secret bits per hour.
Thus, megabit-scale key generation remains possible
with nearest-neighbor source correlations while requiring
only a correlation-length upper bound and vacuum-state
emission probability lower bounds for source characterization.

\section{Conclusions}
\label{sec:conclusion}
We have provided, to our knowledge, the first security proof of DPS QKD
covering source correlations, while substantially reducing the source
characterization required. 
Given an upper bound \(l_c\) on the correlation length,
the proof requires only lower bounds on the vacuum-state
emission probabilities for source characterization. 
Our proof combines the reduction theorem of Ref.~\cite{liftingup2026} with a group-wise construction
of admissible US families isometrically related to the
conditional CS families.
Each constructed US pulse has at most one photon, and
the required photon-number tail bounds can be evaluated
from these vacuum-probability lower bounds.
Bob's single \((l_c+1)\)-pulse-delay Mach--Zehnder
interferometer ensures that his measurements act within
the groups used in the reduction. 
For nearest-neighbor correlations and a bit error rate
of \(1\%\), our numerical results indicate megabit-scale
secret-key generation per hour over tens of kilometers
at a clock rate of \(1\,\mathrm{GHz}\). 
Our proof also applies to uncorrelated sources (\(l_c=0\)).
In this case, our construction gives tighter photon-number
tail bounds and higher key rates than 
the fixed-intensity coherent-state benchmark of Refs.~\cite{npj2019, 2020dpspra}, 
while requiring less
source characterization and allowing bit-dependent
vacuum-state emission probabilities.
These results demonstrate the practical potential of
DPS QKD with correlated sources under substantially
reduced source-characterization requirements.

\section*{Data availability statement}
No experimental data were used in this study.

\section*{Acknowledgements}
We thank Kiyoshi Tamaki for helpful discussions. 
A Mizutani is partially supported by JSPS KAKENHI Grant Number JP24K16977. 
G Curr\'{a}s-Lorenzo acknowledges funding from the European Union's Horizon Europe research and innovation programme under the Marie Sk\l{}odowska-Curie Postdoctoral Fellowship grant agreement No.~101149523.
\'{A} Navarrete acknowledges financial support from the Xunta de Galicia (Conseller\'{\i}a de Educaci\'{o}n, Ciencia, Universidades e Formaci\'{o}n Profesional) through a Xunta de Galicia Postdoctoral Fellowship (No.~ED481B-2025/113).
M Pereira acknowledges support from the Galician Regional Government (consolidation of Research Units: atlanTTic); the Spanish Ministry of Science, Innovation and Universities (MICIU); the Fondo Europeo de Desarrollo Regional (FEDER) through the grant No.~PID2024-162270OB-I00; the European Union's Horizon Europe Framework Programme under the Marie Sk\l{}odowska-Curie Grant No.~101072637 (Project QSI); the project ``Quantum Secure Networks Partnership'' (QSNP, grant agreement No.~101114043); the European Union under the Project IberianQCI (grant No.~101249593), and the Programa de Cooperaci\'{o}n Interreg VI-A Espa\~{n}a-Portugal (POCTEP) 2021--2027 through the project QUANTUM IBERIA.

During the preparation of this manuscript, the authors used ChatGPT
(GPT-6.2, OpenAI) and Claude (Claude Fable 5.2, Anthropic) to assist with
English-language editing, to improve the clarity and structure of selected
passages, and to check the manuscript for internal consistency.
All AI-assisted revisions were critically reviewed, edited, and verified
by the authors, who take full responsibility for the accuracy, integrity,
and originality of the manuscript.

\appendix

\section{Proof of Proposition~\ref{pro:lifting}}
\label{app:lifting}
In this appendix, we prove Proposition~\ref{pro:lifting}.
The proof follows the steps of the proof of Theorem~2 of
Ref.~\cite{liftingup2026}, and we indicate at each step which requirement is
used.
The argument takes place in the phase-error estimation protocol of
Sec.~\ref{sec:ourth2}, in which Alice prepares the state in
Eq.~\eqref{eq:srstate}.
We fix an arbitrary attack by Eve.
Steps~1--4 prove the bound for a single group in a variant of this protocol,
Step~5 transfers it to the phase-error estimation protocol itself, and
Step~6 combines the \(L\) groups.

\textit{Step 1 (Conditioning on the other groups).}
Fix \(w\), and consider the following variant of the phase-error estimation
protocol.
Alice and Bob perform the phase-error measurements only on group \(I_w\).
On all other groups, they proceed as in the entanglement-based protocol, so
that Alice measures her ancillas of these groups in the computational basis
and obtains \(\bm z^{(w)}\).
These ancillas are acted on neither by Eve's attack nor by any operation of
group \(I_w\).
We may therefore assume that this measurement is performed first, and
condition on its outcome.
Projecting these ancillas in Eq.~\eqref{eq:srstate} onto \(\bm z^{(w)}\) and
normalizing, we find that the state conditioned on \(\bm z^{(w)}\) is
\begin{align}
\frac{1}{\sqrt{2^{3M}}}
\sum_{\bm j^{(w)}\in\{0,1\}^{3M}}
\ket{\bm j^{(w)}}_{\bm A^{(w)}}
\ket{\Psi_{\bm{j}^{(w)}\mid\bm{z}^{(w)}}}_{\bm{TR}}.
\label{eq:srstate_cond}
\end{align}
Its weights are equal, so the bits \(\bm j^{(w)}\) are uniformly
distributed, as in the \(M\)-block US protocol.
This is where Requirement~2(i) is used.

\textit{Step 2 (Isometry).}
By Requirement~1,
\(\ket{\Psi_{\bm{j}^{(w)}\mid\bm{z}^{(w)}}}_{\bm{TR}}
=V^{\bm z^{(w)}}\ket{\Phi_{\bm{j}^{(w)}}^{\bm{z}^{(w)}}}_{\bm{S}^{(w)}}\)
for all \(\bm j^{(w)}\).
The state in Eq.~\eqref{eq:srstate_cond} is therefore obtained by applying
\(V^{\bm z^{(w)}}\) to
\begin{align}
\frac{1}{\sqrt{2^{3M}}}
\sum_{\bm j^{(w)}\in\{0,1\}^{3M}}
\ket{\bm j^{(w)}}_{\bm A^{(w)}}
\ket{\Phi_{\bm{j}^{(w)}}^{\bm{z}^{(w)}}}_{\bm{S}^{(w)}},
\label{eq:srstate_US}
\end{align}
which is the state that Alice prepares in the entanglement-based version of
the \(M\)-block US protocol with an admissible US family.

\textit{Step 3 (Effective attack).}
Let \(\mathcal{W}\) be the CPTP map from \(\bm{TR}\) to Bob's systems
\(\bm B\) that describes Eve's attack after her own systems are traced out.
In the actual protocol, Eve has no access to \(\bm R\), and \(\mathcal{W}\)
simply discards these systems; the argument below, however, holds for any
\(\mathcal{W}\).
By conditions~(a) and~(b) of Requirement~2(ii), the data of group \(I_w\)
depend on Bob's systems only through \(\bm B^{(w)}\), so we can trace out his
systems of the other groups.
Consider the map that first applies \(V^{\bm z^{(w)}}\), then
\(\mathcal{W}\), and then this partial trace.
As a composition of an isometry and CPTP maps, it is a CPTP map from
\(\bm S^{(w)}\) to \(\bm B^{(w)}\), i.e., a possible attack on the
\(M\)-block US protocol.

\textit{Step 4 (Applying the US bound).}
By Steps~2 and~3, conditioned on \(\bm z^{(w)}\), the state of
\(\bm A^{(w)}\) and \(\bm B^{(w)}\) is the state that Alice and Bob share in
the \(M\)-block US protocol with an admissible source family under the
attack of Step~3.
By condition~(c) of Requirement~2(ii), \(\vec n^{(w)}\) and
\(e_{\U{ph}}^{(w)}\) are obtained from this state by exactly the operations
that produce \(\vec n\) and \(e_{\U{ph}}\) in the US protocol.
Since Eq.~\eqref{eq:USbound_finite} holds for every admissible family and
any attack, we obtain
\(\Pr[e_{\U{ph}}^{(w)}>\mathcal{E}_{\U{ph}}^{(w)}\mid\bm z^{(w)}]\le\epsilon\)
for every \(\bm z^{(w)}\).
Averaging over \(\bm z^{(w)}\) gives Eq.~\eqref{eq:groupbound_finite} for
the variant protocol of Step~1.

\textit{Step 5 (All groups simultaneously).}
The phase-error rate of the full sifted key is defined in the phase-error
estimation protocol itself, in which the phase-error measurements are
performed on all groups.
This protocol differs from the variant of Step~1 only in the measurements on
the systems of the groups other than \(I_w\).
By conditions~(a) and~(b) of Requirement~2(ii), the operations on group
\(I_w\) act on different systems than those measurements and do not depend
on their outcomes.
The joint distribution of \((\vec n^{(w)},e_{\U{ph}}^{(w)})\) is therefore
the same in both protocols, and Eq.~\eqref{eq:groupbound_finite} holds for
every \(w\) in the phase-error estimation protocol.

\textit{Step 6 (Union bound).}
Suppose that \(e_{\U{ph}}^{(w)}\le\mathcal{E}_{\U{ph}}^{(w)}\) for all \(w\).
Then Eq.~\eqref{eq:ephconcat} of Requirement~2(iii) gives
\(e_{\U{ph}}\le\sum_{w}N_{\mathrm{sift}}^{(w)}\mathcal{E}_{\U{ph}}^{(w)}/N_{\mathrm{sift}}\).
Hence, the event in Eq.~\eqref{eq:CSbound_finite} can occur only if
\(e_{\U{ph}}^{(w)}>\mathcal{E}_{\U{ph}}^{(w)}\) for at least one \(w\).
By Step~5, each of these \(L\) events has probability at most \(\epsilon\),
and the union bound gives Eq.~\eqref{eq:CSbound_finite}.

\section{Proof of Eq.~\eqref{eq:sUlc}}
\label{app:bounds}

In this appendix, we prove Eq.~\eqref{eq:sUlc}. 
Fix \(w\), \(k\in I_w\), and \(\bm z^{(w)}\).
Consider two encoding-bit strings \((j_1,\ldots,j_N)\) and
\((j'_1,\ldots,j'_N)\) that differ only at \(k\), with
\(j_k=0\), \(j'_k=1\), and complementary bits fixed to
\(\bm z^{(w)}\).
By the product structure in Eq.~\eqref{eq:psiTR},
the overlap defined in Eq.~\eqref{eq:defkappa} satisfies
\[
\kappa_k^{\bm z^{(w)}}
=
\prod_{t=k}^{\min(k+l_c,N)}
\left\langle
\psi_{j_t\mid j_{t-1},\ldots,j_{t-l_c}}
\middle|
\psi_{j'_t\mid j'_{t-1},\ldots,j'_{t-l_c}}
\right\rangle.
\]
We extend the single-pulse bound in Eq.~\eqref{eq:derivedpsiphi}
to products by induction.
For any product \(a\) of \(n\ge1\) overlaps satisfying that bound,
we show that
\begin{align}
|1-a|^2
\le
n\frac{1-p_{\mathrm{vac}}^{\mathrm L}}
{p_{\mathrm{vac}}^{\mathrm L}}
(1-|a|^2).
\label{eq:overlap_product_bound}
\end{align}
The case \(n=1\) is Eq.~\eqref{eq:derivedpsiphi}.
Assume the bound holds for all products of \(n\) factors.
Write a product of \(n+1\) factors as \(ab\), where \(a\)
contains the first \(n\) factors and \(b\) is the remaining overlap. 
Writing \(1-ab=(1-a)+a(1-b)\), we have \(|1-ab|\le u+v\),
where \(u:=|1-a|\) and \(v:=|a(1-b)|\).
Applying Young's inequality \(2uv\le u^2/n+nv^2\) to the
cross term in \((u+v)^2\) gives the first inequality below:
\[
\begin{aligned}
|1-ab|^2
&\le
\frac{n+1}{n}|1-a|^2
+(n+1)|a|^2|1-b|^2
\\
&\le
(n+1)\frac{1-p_{\mathrm{vac}}^{\mathrm L}}
{p_{\mathrm{vac}}^{\mathrm L}}
(1-|ab|^2).
\end{aligned}
\]
The second inequality follows from the induction hypothesis for \(a\)
and Eq.~\eqref{eq:derivedpsiphi} for \(b\), completing the induction.

The product defining \(\kappa_k^{\bm z^{(w)}}\) contains
\(\min(L,N-k+1)\) factors, allowing for truncation at the end
of the pulse train.
Applying Eq.~\eqref{eq:overlap_product_bound} to the product \(\kappa_k^{\bm z^{(w)}}\) gives 
\begin{align}
\left|1-\kappa_k^{\bm z^{(w)}}\right|^2
&\le
\min(L,N-k+1)
\frac{1-p_{\mathrm{vac}}^{\mathrm L}}
{p_{\mathrm{vac}}^{\mathrm L}}
\left(
1-\left|\kappa_k^{\bm z^{(w)}}\right|^2
\right)
\notag\\
&\le
\frac{L(1-p_{\mathrm{vac}}^{\mathrm L})}
{p_{\mathrm{vac}}^{\mathrm L}}
\left(
1-\left|\kappa_k^{\bm z^{(w)}}\right|^2
\right).
\label{eq:kappa_product_bound}
\end{align}
The last inequality uses \(\min(L,N-k+1)\le L\).

Using Eq.~\eqref{eq:kappa_product_bound}, 
for \(\kappa_k^{\bm z^{(w)}}\ne1\), the definitions of the constructed states in Eq.~\eqref{eq:defsk} give
\begin{align}
s_k^{\bm z^{(w)}}
=
\frac{
\left|1-\kappa_k^{\bm z^{(w)}}\right|^2
}{
2\left(
1-\operatorname{Re}\kappa_k^{\bm z^{(w)}}
\right)
}
\le
\frac{L(1-p_{\mathrm{vac}}^{\mathrm L})}
{p_{\mathrm{vac}}^{\mathrm L}}
\frac{
1-\left|\kappa_k^{\bm z^{(w)}}\right|^2
}{
2\left(
1-\operatorname{Re}\kappa_k^{\bm z^{(w)}}
\right)
}
=
\frac{L(1-p_{\mathrm{vac}}^{\mathrm L})}
{p_{\mathrm{vac}}^{\mathrm L}}
\,p_k^{\bm z^{(w)}}.
\end{align}
Using \(p_k^{\bm z^{(w)}}=1-s_k^{\bm z^{(w)}}\), we obtain
\begin{align}
s_k^{\bm z^{(w)}}
\le
s_{l_c}^{\mathrm U}
:=
\frac{
L(1-p_{\mathrm{vac}}^{\mathrm L})
}{
p_{\mathrm{vac}}^{\mathrm L}
+
L(1-p_{\mathrm{vac}}^{\mathrm L})
}.
\end{align}
For \(\kappa_k^{\bm z^{(w)}}=1\), the constructed states
are vacuum states, so the same bound holds.

\end{document}